\documentclass[a4paper,11pt]{article}
\usepackage{pos}
\usepackage{amsmath}
\usepackage{subcaption}
\graphicspath{{figures/}}

\title{Thermal photon production in massless boost-invariant gases: yield and anisotropy beyond 14 moments}

\ShortTitle{Thermal photon production in massless boost-invariant gases}

\author*[a,b]{Caio V. P. de Brito}
\author[c]{Gabriel S. Denicol}

\affiliation[a]{Department of Physics, University of Jyväskylä, P.O.B. 35, FI-40014 University of Jyväskylä, Finland}
\affiliation[b]{Helsinki Institute of Physics, P.O.B. 64, FI-00014 University of Helsinki, Finland}
\affiliation[c]{Instituto de F\'{\i}sica, Universidade Federal Fluminense, Av.~Gal.~Milton Tavares de Souza, \\ 
S/N, 24210-346, Gragoatá, Niter\'{o}i, Rio de Janeiro, Brazil}

\emailAdd{caio.vp.debrito@jyu.fi}
\emailAdd{gsdenicol@id.uff.br}

\abstract{We compute the thermal photon emission rate from Compton and annihilation processes in the forward scattering approximation for a single-component classical massless gas undergoing Bjorken expansion. The distribution function is obtained by solving the Boltzmann equation semi-analytically in the relaxation time approximation, and this exact solution is compared to the 14-moment approximation. We find that the hydrodynamic approximation fails to reproduce the angular dependence of the energy-integrated local photon yield, and it underestimates the magnitude of the photon longitudinal anisotropy, with a qualitatively different energy dependence. Nonhydrodynamic terms thus leave a sizable imprint on photon observables, even when the energy-momentum tensor is well described by fluid dynamics.}

\FullConference{
    Hard Probes 2026 -- 13th International Conference on Hard and Electromagnetic Probes of High-Energy Nuclear Collisions \\
    Nashville, TN, USA \\
    June 21--26, 2026
}

\begin{document}
\maketitle

\section{Introduction}
\label{sec:intro}

Thermal photons are produced during the entire evolution of the fireball and leave it essentially without rescattering. Their emission spectrum is sensitive not only to the temperature and flow of the medium but also to its departure from local equilibrium \cite{Shen:2014nfa, Paquet:2015lta}. In numerical simulations of heavy-ion collisions, the nonequilibrium correction to the distribution function of the system is usually taken from the 14-moment approximation \cite{Grad:1949zza, Denicol:2012es}, in which it is fully determined by the fluid-dynamical degrees of freedom --- that is, those contained in the energy-momentum tensor. It was recently shown in Ref.~\cite{deBrito:2026fmi} that the energy-momentum tensor of a massless gas undergoing Bjorken expansion can be accurately described by fluid dynamics while the single-particle distribution function is still far from its hydrodynamic solution. There, it was also shown that this affects the differential photon emission rate at fixed momentum. In this contribution, we address two integrated quantities: the angular distribution of the energy-integrated local photon yield and the photon longitudinal anisotropy. 

\section{Kinetic theory in Bjorken flow}
\label{sec:kinetic-theory}
 
We consider a single-component massless gas of classical particles in a Bjorken expansion \cite{Bjorken:1982qr}. In this flow profile, and assuming the relaxation time approximation \cite{Anderson:1974nyl} for the collision term, the Boltzmann equation takes the form
\begin{equation}
  \label{eq:rta-boltzmann}
  \partial_\tau f_{\mathbf{k}}
  = \frac{1}{\tau_R}
  \bigl( f_{0\mathbf{k}} - f_{\mathbf{k}} \bigr) \; ,
\end{equation}
where $\tau_R = 5\eta/(\varepsilon+P)$ is the relaxation time, with $\varepsilon$ being the energy density, $P$ being the thermodynamic pressure and $\eta$ the shear viscosity coefficient. Furthermore, $f_{0\mathbf{k}} = \exp(\alpha - k_0/T)$ is the Boltzmann distribution, with temperature $T$ and thermal potential $\alpha$.

In the relativistic generalization of Grad's method of moments \cite{Denicol:2012cn}, $f_{\mathbf{k}}$ is expanded in its irreducible moments. Retaining only the terms that appear in the conserved currents leads to the \textit{14-moment approximation} (henceforth also referred to as \textit{hydrodynamic} solution),
\begin{equation}
  \label{eq:14mom}
  f_{\mathbf{k}}^{\text{14-moment}}
  = f_{0\mathbf{k}} \left[ 1
    + \frac{k_0^2}{4T^2}\,P_2(\cos\Theta)\,\frac{\varrho_{2,1}}{\varrho^{\rm eq}_{2,0}} \right] \; ,
\end{equation}
where $P_n$ is the Legendre polynomial of $n$-th order, $\cos\Theta = k_\eta/(\tau k_0)$ and $\varrho_{n, \ell}$ denotes the irreducible moments of $f_{\mathbf{k}}$ in Bjorken flow,
\begin{equation}
  \label{eq:def-moments}
  \varrho_{n,\ell}
  = \int \frac{d^3 \bf k}{(2 \pi)^3  k_0} \, k_0^n\, P_{2\ell}(\cos\Theta)\, f_{\mathbf{k}} \; .
\end{equation}
These fields satisfy an infinite set of coupled differential equations in which each $\varrho_{n,\ell}$ couples only to $\varrho_{n,\ell\pm1}$ \cite{Denicol:2021},
\begin{equation}
  \label{eq:hierarchy-eoms-bjorken}
  \begin{aligned}
    \frac{d \varrho_{n, \ell}}{d \tau} 
    &= - \frac{1}{\tau_R} \left[ \varrho_{n, \ell} - e^\alpha \frac{(n+1)!}{2 \pi^2}T^{n+2} \delta_{\ell 0} \right] 
    - \left[ \frac{2 \ell (2\ell + 1) + n (24\ell^2 + 12 \ell - 3)}{3 (4\ell - 1) (4\ell + 3)} + \frac{2}{3} \right] \frac{\varrho_{n, \ell}}{\tau} \\
    &-2 \ell \frac{(n + 2\ell ) (2\ell - 1)}{(4\ell + 1) (4\ell -1 )} \frac{\varrho_{n, \ell - 1}}{\tau} 
    - (n - 2 \ell -1) \frac{(2\ell + 1) (2\ell + 2)}{(4\ell + 1) (4\ell + 3)} \frac{\varrho_{n, \ell + 1}}{\tau} \; .
  \end{aligned}
\end{equation}
In particular, a hydrodynamic truncation of the moment hierarchy implies taking $\ell_{\rm max} = 1$, thus setting all moments with $\ell > 1$ to zero, which then leads to a closed set of differential equations completely in terms of fluid-dynamical degrees of freedom \cite{Denicol:2012es}. $T$ and $\alpha$ are fixed by Landau matching conditions, $\varrho_{1,0} = \frac{1}{\pi^2} \, e^\alpha \, T^3$ and $\varrho_{2,0} = \frac{3}{\pi^2} \, e^\alpha \, T^4$.

Given an initial condition $f_{\mathbf{k}}(\tau_0)$ and the dynamics of the temperature and thermal potential, the Boltzmann equation, Eq.~\eqref{eq:rta-boltzmann}, can be solved analytically in exact form, without resorting to a reconstruction from its moments,
\begin{equation}
    \label{eq:fk_exact}
    f_{\mathbf{k}} (\tau) 
    = f_{\mathbf{k}} (\tau_0)
    \mathcal{D} (\tau_0, \tau)  
    + \int_{\tau_0}^{\tau}
      \frac{d\tau'}{\tau_R(\tau')}
      \exp \left[ \alpha (\tau') - \frac{k_0 }{T(\tau')} \sqrt{ 1 + \cos^2 \Theta \left( \frac{\tau^2}{\tau'^2} - 1 \right)}\right]
      \mathcal{D} (\tau', \tau) \; ,
\end{equation}
where we defined $\mathcal{D} (\tau_1, \tau_2) = \exp\left[ -\int_{\tau_1}^{\tau_2} d \tau'/\tau_R(\tau') \right]$. $T$ and $\alpha$ are obtained from Eqs.~\eqref{eq:hierarchy-eoms-bjorken} with $\ell_{\rm max} = 20$ (larger values of $\ell_{\rm max}$ do not appreciably change the results) employing Landau matching conditions and then inserted into Eq.~\eqref{eq:fk_exact}, hence leading to an exact semi-analytical solution of the Boltzmann equation. 

In the next section, we quantify how the local photon yield and longitudinal anisotropy are affected by the aforementioned prescriptions for the single-particle distribution function. In all cases, we consider equilibrium initial conditions at $\tau_0 = 0.5$ fm, with $T (\tau_0) = 200$ MeV and $\alpha(\tau_0) = 0$, as well as specific shear viscosity $\eta/s = 0.2$.

\section{Thermal photon emission in the forward scattering approximation}
\label{sec:photon-emission-fsa}

The inclusive photon spectrum in heavy-ion collisions is dominated by decays of hadrons (mainly $\pi^0$) at the end of the evolution. Thermal photons are nevertheless valuable electromagnetic probes that carry information about the quark-gluon plasma and are an essential ingredient for a quantitatively accurate computation of the photon spectrum \cite{Shen:2014nfa, Paquet:2015lta}. Considering only annihilation and Compton processes, the thermal photon emission rate in the forward scattering approximation (FSA) reads \cite{Dusling:2009bc},
\begin{equation}  
  \label{eq:photon-rate-FSA}
  k_0\frac{dN}{d^3 \mathbf{k}}
  = \frac{5}{9} \, \frac{\alpha_e \, \alpha_s}{2\pi^2} \,
  f^{(q)}_{\mathbf{k}} \, T^2 \, \ln \left( \frac{3.7388 \, k_0}{g_s^2 \, T} \right) \; .
\end{equation}
Here, $N$ is the number of photons per unit four-volume, $\alpha_e$ denotes the electromagnetic fine-structure constant and $\alpha_s = g_s^2/(4\pi)$, where $g_s$ is the strong coupling (chosen such that $\alpha_s = 0.3$). Furthermore, $f^{(q)}_{\mathbf{k}}$ is the quark distribution function, which will be approximated using the \textit{hydrodynamic} \eqref{eq:14mom} and \textit{exact} \eqref{eq:fk_exact} solutions of the Boltzmann equation. In addition, since we consider a single-component gas, in this approximation quarks and anti-quarks contribute equally to the photon emission rate.

The emission rate given by Eq.~\eqref{eq:photon-rate-FSA} contains an intrinsic energy cutoff due to the logarithmic term --- hence, physically meaningful results require $k_0/T \geq g_s^2/3.7388 \simeq 1.01$. In what follows, we restrict the photon observables to $1.01 \leq k_0/T \leq 4$. Within this range, the 14-moment distribution, Eq.~\eqref{eq:14mom}, remains positive at all times considered.

\subsection{Angular distribution of the local photon yield}

The \textit{local} photon yield --- that is, the number of photons emitted per unit four-volume per unit $\cos\Theta$ --- is obtained by integrating the photon emission rate, Eq.~\eqref{eq:photon-rate-FSA}, over energy,
\begin{equation}
    \label{eq:local-photon-yield}
    \frac{dN}{\,d\cos\Theta} 
    = 2\pi\int_{k_{0,\min}}^{k_{0,\max}} dk_0\,k_0\left(k_0\frac{dN}{d^3\bf k}\right) \; ,
\end{equation}
with $k_{0,\min}/T \simeq 1.01$ being defined by the energy cutoff required by Eq.~\eqref{eq:photon-rate-FSA} and $k_{0, \rm max} = 4T$.

\begin{figure}[ht]
  \centering
  \includegraphics[width=\textwidth]{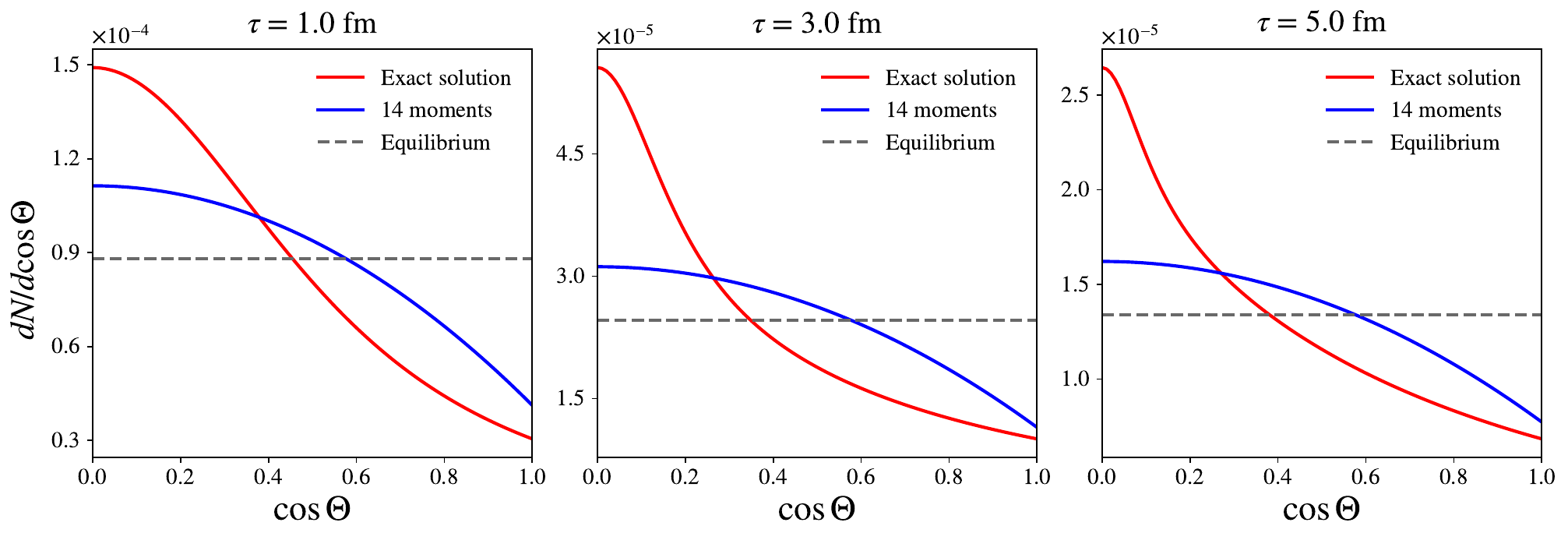}
  \caption{Local photon yield in the FSA as a function of $\cos\Theta$, considering the exact (red curves), 14-moment (blue curves) and equilibrium (gray curves) distribution functions, at $\tau=1$, $3$ and $5$~fm. In all cases, we consider $\tau_0 = 0.5$ fm, $T(\tau_0) = 200$ MeV, $\alpha(\tau_0) = 0$, $\eta/s = 0.2$, $\alpha_s = 0.3$.}
  \label{fig:photon-yield-FSA}
\end{figure}

This quantity is portrayed in Fig.~\ref{fig:photon-yield-FSA} as a function of $\cos\Theta$ at different proper times, where we compare three prescriptions for the quark distribution function, namely the equilibrium distribution (gray curves), the 14-moment approximation (blue curves), and the exact solution (red curves). We observe that the 14-moment approximation underestimates the local photon yield at small values of $\cos\Theta$ and then overestimates the exact result as we probe higher values of $\cos\Theta$. Thus, the exact distribution is considerably more anisotropic. Since the integration limits in Eq.~\eqref{eq:local-photon-yield} do not depend on $\cos\Theta$, each multipole $P_{2 \ell} (\cos\Theta)$ of $f_{\bf k}$ contributes to the local photon yield with the same angular dependence. The 14-moment yield is therefore a quadratic polynomial in $\cos\Theta$, while the shape of the exact yield points to the occurrence of sizable contributions from nonhydrodynamic moments with $\ell \geq 2$, which are naturally absent in the hydrodynamic truncation.

\subsection{Photon longitudinal anisotropy}

To characterize the energy dependence of this anisotropy, we compute the photon longitudinal anisotropy,
\begin{equation}
  \epsilon_{2,\mathbf{k}}
  = \frac{
      \displaystyle\int_{-1}^1 d\cos\Theta\; P_2(\cos\Theta)\;
      k_0\,\frac{dN}{d^3 \bf k}
    }{
      \displaystyle\int_{-1}^1 d\cos\Theta\;
      k_0\,\frac{dN}{d^3 \bf k}
    } \; ,
  \label{eq:photon-anisotropy}
\end{equation}
which measures the angular asymmetry of the differential emission rate. 
\begin{figure}[ht]
  \centering
  \includegraphics[width=\textwidth]{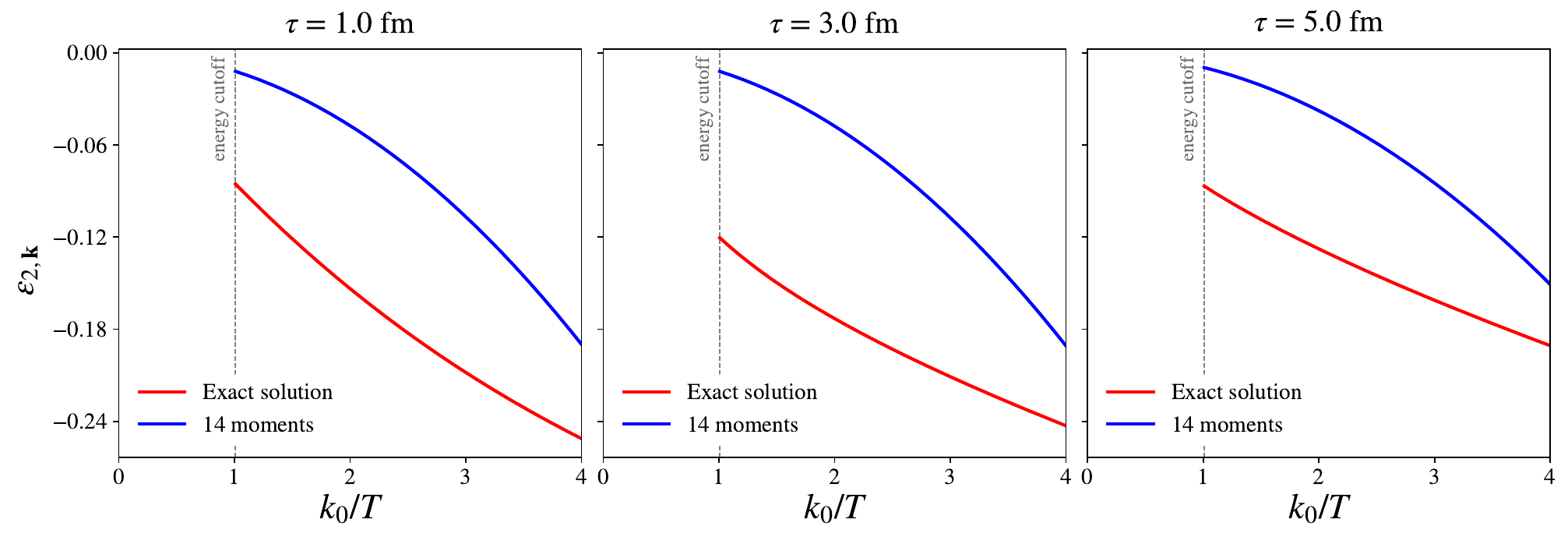}
  \caption{Photon longitudinal anisotropy $\epsilon_{2,\mathbf{k}}$
    as a function of $k_0/T$ at $\tau = 1.0$~fm (left panel), $\tau = 3.0$~fm (central panel) and $\tau = 5.0$~fm (right panel). In all cases, we consider $\tau_0 = 0.5$ fm, $T(\tau_0) = 200$ MeV, $\alpha(\tau_0) = 0$, $\eta/s = 0.2$, $\alpha_s = 0.3$.}
  \label{fig:aniso}
\end{figure}

Figure~\ref{fig:aniso} shows $\epsilon_{2,\mathbf{k}}$ as a function of $k_0/T$ considering the 14-moment truncation (blue curves) and the exact solution (red curves) for the distribution function. First, we observe that nonequilibrium effects shift $\epsilon_{2,\mathbf{k}}$ significantly away from its equilibrium value, which is zero since $f_{0 \bf k}$ is isotropic. Nevertheless, the two solutions considered here show rather distinct features. The 14-moment solution underestimates the magnitude of the exact solution in the entire energy range and is concave, whereas the exact solution is convex, leading to results that differ both qualitatively and quantitatively. The origin of this behavior is that the 14-moment correction grows as $k_0^2$ and is therefore small for $k_0/T \sim 1$, whereas the exact correction is largest at low momenta \cite{deBrito:2026fmi}. Remarkably, the discrepancy persists at $\tau=5$ fm, when the shear-stress tensor is already well reproduced by hydrodynamics. 

\section{Conclusions}
\label{sec:summary}

We have computed the local thermal photon yield and longitudinal anisotropy of a single-component massless gas in Bjorken flow using an exact semi-analytical solution of the Boltzmann equation and the 14-moment approximation. For both observables evaluated, these solutions yield clearly different descriptions. Nonhydrodynamic moments make the local photon yield considerably more anisotropic and change both the magnitude and the energy dependence of the longitudinal anisotropy.
These results suggest that, even though the 14-moment approximation provides a fairly accurate description of the exact energy-momentum tensor, nonhydrodynamic effects might carry substantial contributions to photon observables in heavy-ion collisions.  

\acknowledgments

C.V.P.B.\ is supported by the Research Council of Finland Centre of Excellence in Quark Matter, Project No.\ 364192, and the European Research Council, Project No.\ ERC-2018-ADG-835105 YoctoLHC. G.S.D.\ is supported by Conselho Nacional de Desenvolvimento Científico e Tecnológico through Grant No.~307761/2022-3 and acknowledges the support of the INCT-FNA, Grant No.~408419/2024-5.


\end{document}